\documentclass[sigconf]{acmart}

\usepackage{booktabs} % For formal tables
\usepackage[tight,footnotesize]{subfigure}
\usepackage{microtype}
\usepackage{calc}
\usepackage[capitalize]{cleveref}
\usepackage{balance}
\usepackage{placeins}

\usepackage{url}
\usepackage{listings}
\makeatletter
\newcommand\footnoteref[1]{\protected@xdef\@thefnmark{\ref{#1}}\@footnotemark}
\makeatother

\newcommand{\codeid}[1]{\texttt{#1}}

\def\<#1>{\codeid{#1}}

{\makeatletter
 \gdef\xxxmark{%
   \expandafter\ifx\csname @mpargs\endcsname\relax % in minipage?
     \expandafter\ifx\csname @captype\endcsname\relax % in figure/caption?
       \marginpar{\textcolor{red}{xxx~}}% not in a caption or minipage, can use marginpar
     \else
       \textcolor{red}{xxx~}% notice trailing space
     \fi
   \else
     \textcolor{red}{xxx~}% notice trailing space
   \fi}
 \gdef\xxx{\@ifnextchar[\xxx@lab\xxx@nolab}
 \long\gdef\xxx@lab[#1]#2{{\bf [\xxxmark \textcolor{red}{#2} --- \textcolor{blue}{#1}]}}
 \long\gdef\xxx@nolab#1{{\bf [\xxxmark \textcolor{red}{#1}]}}
}
\usepackage{xspace}
\newcommand{\cd}{Code Defenders\xspace}
\newcommand{\passau}{the University of Passau\xspace}
\newcommand{\rqanswer}[1]{\par\vspace{0.3em}\noindent\fbox{\begin{minipage}{0.94\columnwidth}\textbf{Answer.} #1\end{minipage}}\par}
\newcommand{\PaperNumParticipants}{24}
\newcommand{\PaperMinAge}{20}
\newcommand{\PaperMaxAge}{57}
\newcommand{\PaperMeanAge}{23.7}
\newcommand{\PaperMinSemester}{1}
\newcommand{\PaperMaxSemester}{7}
\newcommand{\PaperMeanSemester}{4.7}

\newcommand{\PaperNumMale}{17}
\newcommand{\PaperNumFemale}{6}
\newcommand{\PaperNumNonbinary}{1}

\newcommand{\PaperNumJavaAtLeastThreeYears}{14}
\newcommand{\PaperNumJunitLessSixMonths}{14}
\newcommand{\PaperNumJunitAtLeastOneYear}{7}
\newcommand{\PaperMeanQuizCorrect}{3.88}
\newcommand{\PaperNumQuizAtLeastFour}{16}
\newcommand{\PaperNumQuizNoneCorrect}{1}

\newcommand{\PaperNumValidTestsUserStudy}{888}
\newcommand{\PaperNumDefenderTestsUserStudy}{836}
\newcommand{\PaperNumValidMutantsUserStudy}{1,446}

\newcommand{\PaperByteVectorCoverageLlm}{96.0\%}
\newcommand{\PaperByteVectorCoverageHuman}{48.7\%}
\newcommand{\PaperCharRangeCoverageLlm}{98.5\%}
\newcommand{\PaperCharRangeCoverageHuman}{75.8\%}

\newcommand{\PaperDefenderTestKillRateLlm}{49.5\%}
\newcommand{\PaperDefenderTestKillRateHuman}{36.0\%}
\newcommand{\PaperDefenderFreshKillsLlm}{0.48}
\newcommand{\PaperDefenderFreshKillsHuman}{1.11}
\newcommand{\PaperMutantUnkilledLlm}{5.4\%}
\newcommand{\PaperMutantUnkilledHuman}{7.0\%}
\newcommand{\PaperMutantEvasionLlm}{49.2\%}
\newcommand{\PaperMutantEvasionHuman}{43.6\%}
\newcommand{\PaperMutantStillbornLlm}{15.7\%}
\newcommand{\PaperMutantStillbornHuman}{4.9\%}

\newcommand{\PaperHumanAttUnkilledVsLlm}{13.0\%}
\newcommand{\PaperHumanAttStillbornVsHuman}{4.9\%}
\newcommand{\PaperHumanAttStillbornVsLlm}{35.6\%}
\newcommand{\PaperHumanDefTestsVsHuman}{15.6}
\newcommand{\PaperHumanDefTestsVsLlm}{15.4}
\newcommand{\PaperHumanDefMutationVsHuman}{43.7\%}
\newcommand{\PaperHumanDefMutationVsLlm}{42.1\%}

\newcommand{\PaperHumanAttMutantsVsHuman}{44.2}
\newcommand{\PaperHumanAttMutantsVsLlm}{35.8}
\newcommand{\PaperHumanAttPointsVsHuman}{75.7}
\newcommand{\PaperHumanAttPointsVsLlm}{81.3}
\newcommand{\PaperHumanAttFunVsHuman}{2.83}
\newcommand{\PaperHumanAttFunVsLlm}{3.33}

\newcommand{\PaperMeanLlmDefenderInputTokens}{105k}
\newcommand{\PaperMeanLlmDefenderOutputTokens}{8k}
\newcommand{\PaperMeanLlmAttackerInputTokens}{80k}
\newcommand{\PaperMeanLlmAttackerOutputTokens}{28k}

\newcommand{\PaperRqOneDefenderCoverageN}{12}
\newcommand{\PaperRqOneDefenderCoverageEffect}{0.97}

\newcommand{\PaperRqOneDefenderMutationEffect}{0.92}

\newcommand{\PaperRqOneHumanEvasionCi}{[-0.8, +34.9]}

\newcommand{\PaperRqOneMinimumSetEffect}{-1.00}

\newcommand{\PaperPairedAttChallengeEffect}{1.00}

\newcommand{\PaperPairedDefChallengeN}{10}

\newcommand{\PaperPairedDefFunN}{10}

\newcommand{\PaperByteVectorGames}{19}
\newcommand{\PaperCharRangeGames}{16}
\newcommand{\PaperByteVectorLlmGames}{15}
\newcommand{\PaperCharRangeLlmGames}{8}

\newcommand{\PaperAttackerLlmGamesByteVector}{8}

\newcommand{\PaperDefenderLlmGamesByteVector}{7}
\newcommand{\PaperDefenderLlmGamesCharRange}{3}
\newcommand{\PaperEvasionStratumByteVector}{33.1}
\newcommand{\PaperAttFunStratumByteVector}{0}
\newcommand{\PaperAttFunStratumCharRange}{+1}
\newcommand{\PaperDefChallengeStratumByteVector}{+1}
\newcommand{\PaperDefChallengeStratumCharRange}{0}
\newcommand{\PaperDefFunStratumByteVector}{-1}
\newcommand{\PaperDefFunStratumCharRange}{+1}
\newcommand{\PaperEvasionStratumCharRange}{-11.0}
\newcommand{\PaperEvasionStratumByteVectorN}{7}
\newcommand{\PaperEvasionStratumCharRangeN}{4}
\newcommand{\PaperNumClassRobustRqOne}{3}
\newcommand{\PaperNumGamesAnalysed}{35}
\newcommand{\PaperNumAttackerWins}{28}
\newcommand{\PaperNumDefenderWins}{7}

\newcommand{\PaperNumLlmDefGames}{12}
\newcommand{\PaperNumLlmDefWins}{2}
\newcommand{\PaperNumLlmFirstRound}{11}
\newcommand{\PaperNumLlmSecondRound}{12}
\newcommand{\PaperRqOneDefenderCoverageHolmP}{p_{\mathrm{Holm}}=0.004}
\newcommand{\PaperRqOneDefenderMutationHolmP}{p_{\mathrm{Holm}}=0.005}

\newcommand{\PaperRqOneHumanEvasionHolmP}{p_{\mathrm{Holm}}=0.067}
\newcommand{\PaperRqOneMinimumSetMedianDifference}{6.0}
\newcommand{\PaperRqOneMinimumSetHolmP}{p_{\mathrm{Holm}}=0.004}

\newcommand{\PaperPairedAttChallengeHolmP}{p_{\mathrm{Holm}}=0.039}
\newcommand{\PaperPairedAttChallengeN}{12}

\newcommand{\PaperAttChallengeMedVsHuman}{2.0}
\newcommand{\PaperAttChallengeMedVsLlm}{3.5}

\newcommand{\PaperPairedAttFunHolmP}{p_{\mathrm{Holm}}=0.656}

\newcommand{\PaperPairedDefChallengeHolmP}{p_{\mathrm{Holm}}=0.656}

\newcommand{\PaperPairedDefFunHolmP}{p_{\mathrm{Holm}}=0.656}
\newcommand{\PaperMedianFirstTestLlm}{24}
\newcommand{\PaperMedianFirstTestHuman}{408}

\newcommand{\PaperTestsFirstFiveLlm}{8.9}
\newcommand{\PaperTestsFirstFiveHuman}{1.4}

\newcommand{\PaperGapLlmAtt}{33}
\newcommand{\PaperGapHumanAttVsHuman}{21}
\newcommand{\PaperGapHumanAttVsLlm}{24}
\newcommand{\PaperKillLatencyHumHum}{758}

\newcommand{\PaperKillLatencyHumLlm}{196}

\newcommand{\PaperFateSurvivedHumHum}{60.1\%}
\newcommand{\PaperFateSurvivedHumLlm}{21.9\%}

\newcommand{\PaperFateLostDuelHumLlm}{9.8\%}
\newcommand{\PaperLateMutantShareLlm}{15.7\%}
\newcommand{\PaperLateMutantShareHuman}{9.7\%}
\newcommand{\PaperLateUnkilledPct}{72.2\%}
\newcommand{\PaperEarlyUnkilledPct}{46.3\%}

\newcommand{\PaperKmMedianHumLlm}{2.7}

\newcommand{\PaperLiveMutantsPlateauHumLlm}{10.0}
\newcommand{\PaperCovTenMinLlm}{86.4\%}
\newcommand{\PaperCovTenMinHuman}{21.9\%}
\newcommand{\PaperAttackerMethodsLlm}{3.2}
\newcommand{\PaperAttackerMethodsHuman}{10.8}
\newcommand{\PaperTopMethodShareLlm}{76.0\%}
\newcommand{\PaperTopMethodShareHuman}{26.1\%}

\newcommand{\PaperDuelClaimRateLlmDef}{11.9\%}
\newcommand{\PaperDuelClaimRateHumanDefVsLlm}{8.5\%}
\newcommand{\PaperDuelClaimRateHumanDefVsHuman}{3.8\%}

\newcommand{\PaperDuelLlmAttClaims}{41}
\newcommand{\PaperDuelLlmAttProven}{34}

\newcommand{\PaperDuelHumanAttVsLlmClaims}{51}
\newcommand{\PaperDuelHumanAttVsLlmProven}{3}
\newcommand{\PaperDuelHumanAttVsLlmConceded}{22}
\newcommand{\PaperDuelHumanAttVsLlmLost}{21}
\newcommand{\PaperDuelHumanAttVsLlmVoided}{5}
\newcommand{\PaperDuelLlmAttLost}{7}

\newcommand{\PaperDuelPointsForfeitedVsLlm}{550}
\newcommand{\PaperDuelPointsForfeitedHumanHuman}{71}
\newcommand{\PaperDuelLlmDefClaimsKillable}{22}

\newcommand{\PaperTestCompileFailPctHuman}{22.9\%}
\newcommand{\PaperTestCompileFailPctLlm}{21.5\%}
\newcommand{\PaperTestFailsOriginalPctHuman}{23.7\%}
\newcommand{\PaperTestFailsOriginalPctLlm}{4.9\%}
\newcommand{\PaperTestValidPctHuman}{53.4\%}
\newcommand{\PaperTestValidPctLlm}{73.6\%}
\newcommand{\PaperMutantCompileFailPctHuman}{8.8\%}
\newcommand{\PaperMutantCompileFailPctLlm}{0.4\%}
\newcommand{\PaperDuelTestAttemptsHumanVsLlm}{26}
\newcommand{\PaperDuelTestValidHumanVsLlm}{8}

\newcommand{\PaperDefInvalidVsLlmPct}{52.6\%}
\newcommand{\PaperDefInvalidVsHumanPct}{40.3\%}

\newcommand{\PaperPairedDefInvalidHolmP}{p_{\mathrm{Holm}}=0.590}
\newcommand{\PaperPairedDefInvalidN}{11}
\newcommand{\PaperLlmDefRuleRejections}{57}
\newcommand{\PaperLlmDefCompileRejections}{145}
\newcommand{\PaperLlmDefFailsOriginalRejections}{33}
\newcommand{\PaperLlmAttRuleRejections}{303}
\newcommand{\PaperLlmAttCompileRejections}{2}
\newcommand{\PaperRepairConvsAtt}{203}
\newcommand{\PaperRepairSuccessAtt}{190}
\newcommand{\PaperRepairConvsDef}{117}
\newcommand{\PaperRepairSuccessDef}{107}
\newcommand{\PaperRepairExhausted}{14}
\newcommand{\PaperRepairConvsSuite}{22}
\newcommand{\PaperRepairSuccessSuite}{19}

\newcommand{\PaperRepairCutOff}{8}
\newcommand{\PaperRepairNoReply}{1}
\newcommand{\PaperTestAssertsMeanLlm}{1.9}
\newcommand{\PaperTestAssertsMeanHuman}{1.3}

\newcommand{\PaperTestCommentPctLlm}{25.8\%}
\newcommand{\PaperTestCommentPctHuman}{1.7\%}
\newcommand{\PaperMutantMultiLinePctLlm}{62.7\%}
\newcommand{\PaperMutantMultiLinePctHuman}{6.1\%}

\newcommand{\PaperExampleBroadTestKillRate}{54.4\%}
\newcommand{\PaperExampleFocusedTestKillRate}{44.2\%}
\newcommand{\PaperFutureInterestN}{22}
\newcommand{\PaperFutureInterestMedian}{3}
\newcommand{\PaperFutureInterestPositive}{9}
\newcommand{\PaperFutureInterestNegative}{8}

\newcommand{\PaperDefenderGameCostUsd}{\$0.30}
\newcommand{\PaperAttackerGameCostUsd}{\$0.54}

\definecolor{ScarletRed}{rgb}{0.80,0.00,0.00}

\newif\ifdraft
\draftfalse

\ifdraft
	\newcommand\remark[1]{%
		\mymarginpar{\raggedright\hbadness=10000\tiny\it #1\par}}
	\newcommand{\TODO}[1]{\textbf{\textcolor{ScarletRed}{[TODO: #1]}}\xspace}
\else
	\newcommand\remark[1]	{}
	\newcommand{\TODO}[1]{}
\fi

\copyrightyear{2026}
\acmYear{2026}
\setcopyright{cc}
\setcctype{by}
\acmConference[Koli Calling '26]{26th Koli Calling International Conference on Computing Education Research}{November 05--08, 2026}{Koli, Finland}
\acmBooktitle{26th Koli Calling International Conference on Computing Education Research (Koli Calling '26), November 05--08, 2026, Koli, Finland}
\acmDOI{10.1145/3856208.3856241}
\acmISBN{979-8-4007-2752-8/2026/11}

\begin{document}

\title{AI Defenders: Large Language Model Opponents for Practising Mutation Testing in Code Defenders}

\author{Aaron Prott}
%\author{Steffen Herbold}
%\author{Gordon Fraser}
\affiliation{%
  \institution{University of Passau}
  \city{Passau}
  \country{Germany}
}
\email{prott@fim.uni-passau.de}

\author{Gordon Fraser}
\affiliation{%
  \institution{University of Passau}
  \city{Passau}
  \country{Germany}
}
\email{gordon.fraser@uni-passau.de}

\author{Steffen Herbold}
\affiliation{%
  \institution{University of Passau}
  \city{Passau}
  \country{Germany}
}
\email{steffen.herbold@uni-passau.de}

\begin{abstract}
  Code Defenders is a mutation testing game in which students practise
  writing tests and mutants by competing against each other.  This
  interaction makes learning about testing engaging, but it also
  creates a dependence on suitable opponents: students need other
  players for self-study, and instructors need class games where
  opposing teams remain active and balanced.  To address this problem,
  we integrated Large Language Models (LLMs) as attackers and
  defenders into Code Defenders.
  Generating tests is a common use case for LLMs, but that does not
  make them meaningful players.  We therefore
  evaluated the LLM players, driven by \<gpt-5.2>, in a controlled
  study with \PaperNumParticipants{} undergraduate students, where each
  student played one game against another student and one game against
  an LLM opponent.
  LLM defenders achieved higher coverage and mutation scores than
  student defenders, while LLM attackers largely matched student
  attackers.  Attackers reported
  more challenge against LLM defenders, and submitted fewer mutants,
  more of which no test in the study killed.  The LLM usage of the
  entire study cost under \$10, making LLM players a promising
  enhancement of Code Defenders for self-study and classroom use.
\end{abstract}




\maketitle

\section{Introduction}
\label{sec:introduction}

Software testing is central to software development, and the rise of
agentic coding only increases its importance.  Testing nevertheless
remains difficult to teach effectively.
Students often experience testing as an afterthought to programming,
and introductory courses struggle to provide enough practice for
students to see the value of systematic test
design~\cite{challenges_testing_education}.  Mutation testing can make
this value concrete: a test suite is judged by whether it detects
small injected defects, which gives students direct feedback about the
fault-detection power of their
tests~\cite{mutation_testing_development}.  However, it also
introduces concepts that are hard to motivate in the abstract, such as
equivalent mutants and the difference between coverage and fault
detection.

\cd addresses this teaching problem by turning mutation testing into a
game~\cite{codedefenders_crowdsourcing,codedefenders_gamification}.
Students play as attackers, who submit faulty variants of a Java
class, and defenders, who submit JUnit tests that try to reveal these
faults.  This gives students a reason to write tests, inspect
feedback, and react to the work of other players.  The same
mechanic that makes \cd engaging, however, also limits when it can be
used: as a competitive multi-player activity, it restricts how much
students can practise alone.  During classroom
sessions, teams can be uneven in skill or number of players, games can become stale when one side
stops producing useful submissions, and small courses may not have
enough players to form balanced matches.  An artificial player could
therefore serve two teaching needs: it could make individual practice
possible, and it could help instructors keep classroom games balanced
and active.

Large language models (LLMs) offer a possible way to implement such
artificial players.  They can generate tests and
mutants~\cite{llm_unit_tests,llm_mutants}, and \cd has already served
as a benchmark for comparing LLMs on these tasks \cite{CDBench}.
However, a useful opponent must sustain the game without distorting
the practice activity, and must be practical to run in a course.  A defender that immediately
floods the game with tests, or an attacker that mutates the same
method repeatedly, may be technically successful while providing a
narrow or unnatural learning experience.  The design target is
therefore not an LLM that merely wins, but one that can be deployed as
a controllable teaching opponent.  This paper introduces an extension
of \cd that integrates LLM players in that role.
%LLM players can be assigned to games like regular players,
%while their prompts and decision logic remain configurable.  This
%paper evaluates one fixed configuration for each role.

To study the suitability of the LLM-controlled attackers and
defenders, we evaluated them with \PaperNumParticipants{}
undergraduate students.  Each student played two 30-minute games in
the same role: one against another student, and one against an LLM
opponent.  We use the resulting game logs, questionnaires, post-game
surveys, and LLM conversation data to answer three research
questions:
\begin{description}
  \item[RQ1] How effective are LLM opponents at playing \cd compared to human
  students?
  \item[RQ2] How does playing against an LLM opponent affect students'
  gameplay and experience?
  \item[RQ3] What controls and costs shape the classroom deployment of
  LLM opponents?
\end{description}

The results suggest that LLM opponents can make \cd usable for
individual practice and classroom orchestration.  Using \<gpt-5.2>,
LLM defenders generated high-coverage test suites with higher mutation
scores than student defenders, and students playing as attackers
reported significantly more challenge.  Against these defenders,
students submitted fewer mutants, but a larger share of them resisted
every observed test.
%At the same time, students lost almost all
%equivalence duels against the LLM defender's aggressive claims, often
%conceding mutants that were demonstrably killable.
%
LLM attackers, in contrast, matched student attackers on how often
their mutants were killed, but their method-focused strategy
concentrated mutants on only a few methods. While students recognised LLM defenders by their pace and
volume, they did not reliably identify LLM attackers, except when
they noticed this concentration.
These findings support using LLM players for homework, self-study, and
keeping classroom games active, but they also point to a need for
pedagogical control over pace, diversity, repairs, and equivalence
claims.
%, and equivalence claims.
%They concern gameplay and
%reported experience for the evaluated model and configurations, not
%learning gains.

%%% Local Variables:
%%% mode: latex
%%% TeX-master: "../main"
%%% End:

\section{Background}
\label{sec:background}

\subsection{Teaching Software Testing}

Software testing is difficult to integrate into computing curricula
because it competes with programming content that students often
perceive as more central~\cite{challenges_testing_education}.
Students may also see tests as secondary artifacts, written only
because a course or tool requires them.  This makes it hard to teach
testing as a design activity: choosing inputs, defining expected
behaviour, and reasoning about faults.

Several approaches try to make testing more concrete.  Automated
feedback shows coverage, failing assertions, or quality problems in
tests \cite{test_quality_feedback,survey_coverage_tools}, and
test-generation tools produce examples and baselines, but neither
explains why a test is useful.  Gamified settings turn test quality
into an interactive goal, giving students a reason to improve tests
beyond a static checklist \cite{codedefenders_gamification}.
Mutation testing is particularly suitable for this because it gives
immediate feedback about whether tests detect subtle faults, and it is
itself a valuable learning
objective~\cite{mansur2024mutating,mansur2026improving,delgado2021mutation,tavares2024frafol}.

\subsection{Mutation Testing}

Mutation testing evaluates tests by applying small syntactic changes
to the program under test and checking whether the tests detect the
resulting faulty versions, called mutants
\cite{mutation_testing_development}.  A mutant is killed if at
least one test fails on the mutated program while passing on the
original program; otherwise it remains alive.  The proportion of
mutants killed by a test suite is the mutation score, which is
intended to guide improvements to tests
\cite{mutation_scores_real}. However, a central challenge in mutation
testing is equivalence: Some syntactic changes do not alter the
observable behaviour of the program, so no test can kill the resulting
mutant.  Detecting such equivalent mutants is undecidable in general
\cite{eq_mutants_problem}.  This matters in education because students
need to learn that not every surviving mutant points to a missing
test.

\subsection{Code Defenders}

\begin{figure}
  \centering
  \subfigure[Attacker view]{%
    \includegraphics[width=0.49\columnwidth]{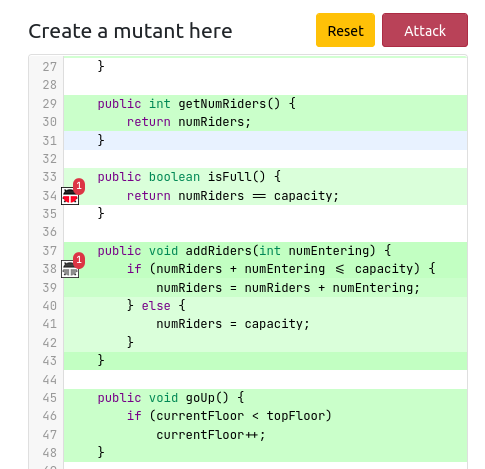}}
  \hfill
  \subfigure[Defender view]{%
    \includegraphics[width=0.49\columnwidth]{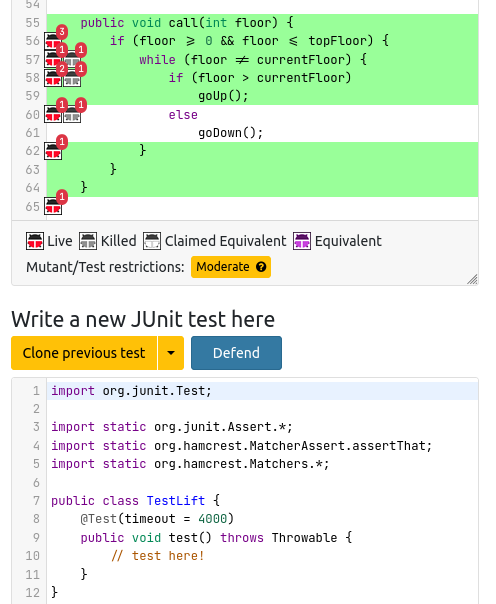}}
  \Description{Two screenshots of the Code Defenders game interface. The
  attacker view shows the class under test in an editor with mutant icons in
  the margin and an Attack button. The defender view shows the same class with
  icons for live, killed, claimed equivalent, and equivalent mutants, and a
  second editor holding a JUnit test template next to a Defend button.}
  \caption{The two player views of \cd. Attackers edit the class under test
  directly in the browser to submit mutants (a). Defenders write JUnit
  tests against the accumulating mutants, whose state, including equivalence
  claims, is shown as icons next to the affected lines (b).}
  \label{fig:game-views}
\end{figure}

\cd turns mutation testing into a competitive
activity~\cite{codedefenders_crowdsourcing}.  Attackers modify a Java
class under test to create mutants.  Defenders write JUnit tests that
try to kill these mutants.  Attackers score a point for every test a mutant
survives, while defenders score points when their tests kill mutants.  \Cref{fig:game-views} shows the two player
views: both roles work directly in the browser, the attacker editing
the class under test and the defender writing tests against the
accumulating mutants, whose state is shown as icons next to the
affected lines.
The game also exposes the equivalent mutant problem through
equivalence duels:  When a defender claims that a surviving mutant is
equivalent, the attacker must provide a test that distinguishes the
mutant from the original class.  If the attacker succeeds, the mutant
is not equivalent; otherwise the defender's claim is accepted.  This
mechanic turns an abstract testing limitation into an interactive part
of the game.

\cd has been found to motivate students to engage with mutation
testing~\cite{codedefenders_gamification,codedefenders_report}.
However, these studies assume that human opponents are available:
without an opponent the game cannot be played as intended, and even in
classroom settings it can be difficult to build teams of student
attackers and defenders such that games remain balanced and engaging.

%%% Local Variables:
%%% mode: latex
%%% TeX-master: "../main"
%%% End:

\section{LLM Players for Code Defenders}
\label{sec:approach}

We extend \cd with artificial attackers and defenders.  These LLM
players inspect the current state, choose an action, submit a test or
mutant depending on their role, and receive the ordinary validation
and scoring feedback.  We integrate this interaction into the regular game loop,
where role-specific strategies determine when and what a player
attempts, and prompts translate the relevant game state into the
context needed for that attempt.  The resulting tests, mutants, and
equivalence decisions pass through the same validation and scoring
mechanisms as student actions.

\subsection{Runtime Integration}

\begin{figure}
  \centering
  \includegraphics[width=0.6\columnwidth]{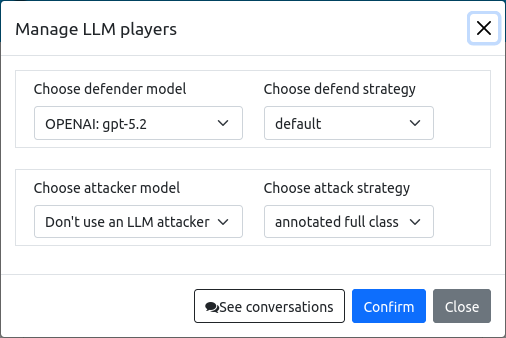}
  \Description{Screenshot of the Manage LLM players dialog with dropdown menus
  to choose a defender model and strategy and an attacker model and strategy,
  and a button labelled See conversations.}
  \caption{Adding LLM players to a game: each role can be paired with a model
  and one of the available strategies.}
  \label{fig:llm-config}
\end{figure}

\begin{figure}
  \centering
  \includegraphics[width=0.7\columnwidth]{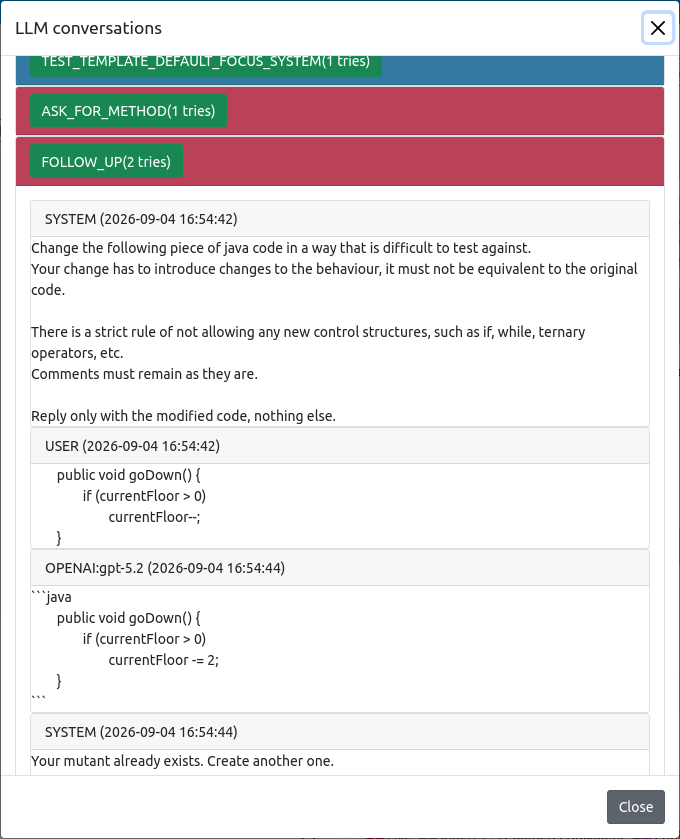}
  \Description{Screenshot of the Code Defenders conversation view showing a list
  of messages exchanged with an LLM attacker.}
  \caption{Conversation view for an LLM attacker. Instructors and game owners
  can inspect the prompt and response history behind submitted mutants and
  tests.}
  \label{fig:conversation-screenshot}
\end{figure}

We implemented LLM players directly in \cd.  Instructors can add an
LLM attacker, an LLM defender, or both to a game, pairing each role
with a model and a strategy in the dialog shown in
\cref{fig:llm-config}.  As long as the player is active, it
periodically constructs a role-specific prompt from the current game
state, sends it to an LLM provider, extracts a test or mutant from the
response, and submits it through the normal validation pipeline.
The minimum interval between these actions is configurable; all
experiments in this paper use the default of 30 seconds, derived from
the pace of individual human actions in earlier classroom usage of
\cd. The implementation currently
supports OpenAI models and self-hosted models exposed through Ollama.
Instructors can inspect the prompt and response history behind every
submitted test and mutant as shown
in~\cref{fig:conversation-screenshot}.

% Generated by scripts/generate_paper_artifacts.R. Do not edit manually.

\subsection{Evaluated Strategies}
\label{sec:strategies}

The implementation packages a player's prompts and decision logic into
a replaceable strategy, selected by name in \cref{fig:llm-config}, so
that instructors can adapt its behaviour.
%We do not compare alternative
%configurations in this paper; the remainder of this section describes
%only the fixed defender and attacker configurations used throughout
%the evaluation.
%
Our defender strategy first creates a broad suite and then
switches to individual test generation.  It is intended to combine
availability with a recognisable testing workflow: establish baseline
coverage, then react to surviving mutants.
Our attacker strategy is more conservative and
method-focused: the attacker first selects a method using compact
game-state annotations and then mutates only that method. Mutating one selected method at a time avoids invalid
full-class edits, but it also narrows the attacker's style.
Equivalence duels are triggered during the regular turn cycle: Before
an LLM defender takes its normal action, it claims one randomly
selected living mutant that has survived at least ten tests, if such
a mutant exists.  Like human players, attackers that have been challenged need
to engage with the duel before they can continue creating mutants.

\subsection{Prompt Design}

The LLM sees compact prompts containing relevant information about the
mutants and tests also available to human players.
\Cref{fig:prompt-example} shows the two most important pieces of
context: an instruction-oriented defender prompt and the method-level
summary used by the attacker.
%The goal is to give the model enough
%information to play the game while keeping the prompt close to what an
%instructor could inspect and debug.
The prompt templates are configurable: an instructor can clone a
strategy and customise its templates, whose placeholders
are filled from the game state at prompt time.  Dependency classes can
be included in the prompt context, although \cd games normally use
small, self-contained classes.

% Generated by scripts/generate_paper_artifacts.R. Do not edit manually.
\begin{figure}
  \centering
  \begin{minipage}{0.94\columnwidth}
    \footnotesize\ttfamily
    Defender individual-test prompt excerpt:\\
    Your task is to write a single unit test.\\
    The test must detect changes called mutants.\\
    The test must target the method \$\{focused\_method\}.\\
    Use at most 2 assertions.\\[0.6em]
    Attacker method-selection excerpt:\\
    public ByteVector putByte(final int b)\\
    coverage: 3, killed: 0, alive: 7\\
    public ByteVector put11(final int b1, final int b2)\\
    coverage: 2, killed: 0, alive: 0
  \end{minipage}
  \Description{Excerpt of a defender prompt and an attacker method-selection
  prompt containing method signatures and coverage, killed, and alive mutant
  counts.}
  \caption{The LLM players receive compact prompts and game-state summaries
  rather than direct access to the full database. The attacker excerpt shows
  the method-level information used by the evaluated attacker configuration.}
  \label{fig:prompt-example}
\end{figure}

The defender strategy uses two prompt contexts.  At the
beginning of the game, the system prompt asks the model to write a complete JUnit
test suite for the class under test.  The user message contains the
unmodified Java class, without game-state annotations or existing
mutants.  The prompt specifies the \cd constraints that matter for
submission: each test must be self-contained, use at most two
assertions, and the response must contain only Java test code.  The
returned test class is parsed into individual test methods, as
accepted by \cd.

Once the initial suite has been submitted, the defender switches to
individual test generation.  The system prompt now asks for a single
JUnit test that detects mutants in the class.  The context is still
deliberately compact: the user message contains only the class under
test, and a target method that contains a living mutant that has been
drawn uniformly at random.  The model is not given direct access to
the underlying game records, opponent identities, or the full history
of previous conversations.

The attacker strategy uses a two-stage prompt.
The first stage is a target-selection conversation.  The system prompt explains the
\cd attacker role and the point mechanism, then the user message lists
method signatures annotated with three counts: how many tests cover
the method, how many mutants in the method have already been killed,
and how many are still alive.  The model must answer with exactly one
method signature.  This makes the game state visible without showing
every submitted test, mutant, score event, or source line.

The second attacker stage mutates only the selected method.  The user
message contains the source code of that method, and the system prompt
asks for a behaviour-changing edit that is difficult to test,
non-equivalent, and valid under \cd rules.  In particular, in
accordance with these rules the prompt forbids new control structures
and asks for code only.  The returned method body is inserted into the
original class and submitted as a mutant.

\subsection{Validation}

Both roles use bounded multi-turn conversations
\cite{multiturn_conversations}, but generated code is accepted only
through the ordinary \cd validation pipeline.  This pipeline rejects
submissions that do not compile, tests that fail on the original
class, and submissions that violate game-specific fairness rules, such as mutants adding new branches or tests using a random
number generator.  If validation rejects a generated test or mutant,
%or if the attacker response cannot be mapped back to the selected
%method,
the system sends the failed submission and the validation feedback to
the LLM and asks for a corrected response.  For tests, the repair
prompt contains the class under test, the rejected test, and the
validation message; for mutants, it contains the selected method or
generated mutant together with the validation message.  We allow up to
three repair attempts and then discard the conversation, because early
misunderstandings can otherwise accumulate and become hard to
correct~\cite{labanLLMsGetLost2025}.  One practical exception was
necessary for LLM attackers: comments in generated mutants were
ignored during validation.  Human attackers are normally not allowed
to edit comments, but LLMs frequently included explanatory comments
even when prompted not to do so.  Treating these comments as
irrelevant reduced avoidable rejection without changing the behaviour
of the submitted mutant.

\subsection{Equivalence Duels}

For equivalence duels, the defender-side claim follows the ten-test
rule of \cref{sec:strategies} and never calls the LLM.  The
attacker-side response uses a separate prompt
containing the class under test and the mutant diff, and asks the LLM
to produce a test that kills the challenged mutant.  Validation and
repair follow the same bounded process as ordinary tests.  If no
valid test can be submitted within the attempt limit, the mutant is
accepted as equivalent.  A valid test that fails to kill the mutant
also loses the duel, and a duel still open when the game closes is
decided by whether a test from another game kills the mutant.
Exhausting the limit never happened in our study:
every LLM duel response was valid at the first attempt
(\cref{tab:submission-validity}), in line with prior
results~\cite{CDBench}.

%%% Local Variables:
%%% mode: latex
%%% TeX-master: "../main"
%%% End:

\section{Study Design}
\label{sec:study-design}

The evaluation rests on a controlled user study that compares games
against LLM opponents with games against human opponents.

\subsection{Experimental Setup}

The study was conducted in February 2026 with \PaperNumParticipants{}
undergraduate students from the Software Testing course at \passau, a
mandatory course in the Bachelor of Computer Science degree.  As part
of the course, the students had already learned JUnit and had played
\cd games with only human players in four course sessions.
Participation was voluntary and rewarded with a course bonus, but
performance in the study did not affect the grade.  Students played
under pseudonyms linking questionnaire responses, post-game surveys,
and game logs, and all consented to pseudonymised analysis.  Before
the games, participants completed a pre-study questionnaire covering
demographics, Java and JUnit experience, and a five-question JUnit
quiz.  After each game, they completed a post-game survey rating the
opponent's programming skill and resourcefulness, the experienced
challenge and fun, whether they believed the opponent was human or AI,
and a free-text reason for this judgement.  A final survey after the
second game asked whether participants could imagine playing against
LLM players in the future and invited further comments.

The participants were
\PaperMinAge{} to \PaperMaxAge{} years old (mean \PaperMeanAge{}) and
in semesters \PaperMinSemester{} to \PaperMaxSemester{} (mean
\PaperMeanSemester{}).
%\PaperNumComputerScience{} participants studied Computer Science,
%\PaperNumInternetComputing{} Internet Computing, \PaperNumTeaching{}
%Computer Science for a teaching post, and
%\PaperNumArtificialIntelligence{} Artificial Intelligence.
\PaperNumMale{} identified as male, \PaperNumFemale{} as
female, and \PaperNumNonbinary{} as non-binary.  All reported at least
six months of Java experience, \PaperNumJavaAtLeastThreeYears{} of them
at least three years.  Their JUnit experience varied more:
\PaperNumJunitLessSixMonths{} reported less than six months and
\PaperNumJunitAtLeastOneYear{} at least one year.  The mean score in
the five-question JUnit quiz was \PaperMeanQuizCorrect{} of five, with
\PaperNumQuizAtLeastFour{} participants answering at least four
correctly and \PaperNumQuizNoneCorrect{} none.  Games
between students therefore pair very different testing skills, the
imbalance an always-available opponent is meant to absorb.

Each student played two 30-minute one-vs-one games in the same role.
%,
%as summarised in \cref{tab:study-design}.
One game was against another student and one game was against an LLM
opponent, with the order counterbalanced across participants
(\PaperNumLlmFirstRound{} of the LLM games took place in the first
round and \PaperNumLlmSecondRound{} in the second).  The two player
strategies described in \cref{sec:approach} were held fixed across
all games.  The two classes under test, characterised in
\cref{tab:cut-stats}, were \<ByteVector>, a dynamically extensible byte
array with bit-level write methods, and \<CharRange>, an immutable and
optionally negated range of characters.  Both had been used in \cd
before, but not by these students.  The byte-level arithmetic of
\<ByteVector> is the harder of the two to exercise, which shows in the
coverage student defenders reached on it.
Every student played one game on each class so that nobody saw the
same class twice, which means that within a matched pair the class
always differs between the game against the student and the game
against the LLM.
The game interface did not reveal whether the opponent was human or
LLM-controlled: opponent names were hidden, and participants knew that
LLM opponents would occur, but not in which games.  One game had to be
excluded because the student manually joined a game they were not
assigned to, leaving \PaperNumGamesAnalysed{} games for analysis.

%\input{generated/tables/study_design}

% Generated by scripts/generate_paper_artifacts.R. Do not edit manually.
\begin{table}
  \centering
  \caption{Classes under test, with lines of code and of comments (Cmt.), methods including constructors, and the games of each condition played on them, each followed by its split over the two rounds.}
  \label{tab:cut-stats}
  \small\setlength{\tabcolsep}{4pt}
  \begin{tabular}{@{}lrrrrrr@{}}
    \toprule
    &&&& \multicolumn{3}{c@{}}{Games} \\ \cmidrule(l){5-7} Class & LOC & Cmt. & Meth. & Hum./hum. & LLM att. & LLM def. \\
    \midrule
    \<ByteVector> & 154 & 94 & 11 & 4 (2/2) & 7 (3/4) & 8 (4/4) \\
    \<CharRange> & 87 & 112 & 13 & 8 (4/4) & 4 (2/2) & 4 (2/2) \\
    \bottomrule
  \end{tabular}
\end{table}

Rounds are close to even within every condition, but the classes are
not: because classes were assigned to games rather than to conditions,
\PaperByteVectorLlmGames{} of the \PaperByteVectorGames{} \<ByteVector>
games involved an LLM, against \PaperCharRangeLlmGames{} of the
\PaperCharRangeGames{} \<CharRange> games (\cref{tab:cut-stats}).  \<ByteVector> is also the harder class for student defenders
(\cref{tab:defender-quality}), so a pooled comparison could credit the
LLM with part of a class effect.  We therefore repeat every paired
comparison within each class: \PaperAttackerLlmGamesByteVector{} of
the \PaperPairedAttChallengeN{} matched attackers and
\PaperDefenderLlmGamesByteVector{} of the \PaperPairedDefChallengeN{}
matched defenders met the LLM on \<ByteVector> and the remainder on
\<CharRange>, and we report whenever a difference does not hold in
both strata.

The LLM players used \<gpt-5.2>, the most recent OpenAI model at the
time of the study \cite{openai2025gpt52}, queried through the OpenAI
API as snapshot \<gpt-5.2-2025-12-11>.  Sampling
used the API defaults, temperature 1 and top-p 1, reasoning
effort was \<none> and verbosity \<medium>, and no model-side tools
were enabled.  Each action produced at most one submission, repairs were
bounded at three attempts, and actions were at least 30 seconds apart.
The complete prompts are part of the
released source of our extension.

\subsection{Data and Metrics}

Each role was played by a student or by an LLM, giving the four
player-role combinations we refer to throughout: student attacker,
student defender, LLM attacker, and LLM defender.  No two LLM players
ever met, so games come in three kinds: student against student,
student attacker against LLM defender, and LLM attacker against
student defender.  RQ1 compares the two actor types within each role,
RQ2 keeps the student fixed and varies the opponent, and RQ3 uses only
games containing an LLM.

We analysed the game data stored by \cd together with the
questionnaires and surveys described above.  We also computed kill
maps offline: for each class under test, we executed every valid test
written for it in any game against every compiled mutant and recorded
whether the test killed it; we call these the observed tests.
Identical tests and mutants were deduplicated for execution and then
mapped back to the original submissions before analysis.  After
filtering invalid submissions, \PaperNumValidTestsUserStudy{} tests
and \PaperNumValidMutantsUserStudy{} mutants remain;
\PaperNumDefenderTestsUserStudy{} of the tests are regular defender
submissions and the rest attacker responses to equivalence claims.

\Cref{tab:metrics} lists the metrics and where we use them.  Line
coverage is the share of lines any test of the suite reached, from the
per-test coverage \cd records; the killing set is a greedy cover that
repeatedly adds the study test killing most of a game's remaining
killable mutants.  \cd stores no game outcome, so we
compute it from submission points and duel bonuses.  In-game mutant
fates combine kill maps with submission timestamps: a mutant dies at
submission, later when a killing test arrives, or not at all; duel
concessions and forfeits are counted separately, and censored in the
time-resolved analyses because duels carry no timestamp.  \cd applies
its fairness rules before recording a submission at all, so validity
describes what got past those rules, for human and LLM players alike;
the rule-level rejections leave a trace only in the LLM message log,
which we examine for RQ3.

\begin{table}
  \centering
  \caption{Metrics and the research questions that use them.}
  \label{tab:metrics}
  \footnotesize
  \begin{tabular}{@{}llr@{}}
    \toprule
    Metric & Captures & RQ \\
    \midrule
    \multicolumn{3}{@{}l}{\textit{Defender output}} \\
    Line coverage & lines the suite executes & 1 \\
    Mutation score & mutants the suite kills & 1 \\
    Kill rate & observed mutants killed, per test & 1 \\
    Fresh kills & live mutants a test kills first, per test & 1 \\
    Win rate & games won on points & 1 \\
    \multicolumn{3}{@{}l}{\textit{Attacker output}} \\
    Unkilled share & mutants no observed test kills & 1, 2 \\
    Evasion rate & covering tests that fail to kill & 1 \\
    Stillborn rate & mutants an existing test kills & 1, 2 \\
    Lifespan, points & time a mutant survives, score earned & 1, 2 \\
    Method spread & methods mutated per game, top-method share & 3 \\
    Killing set & greedy cover of killable mutants & 1 \\
    \multicolumn{3}{@{}l}{\textit{Across roles}} \\
    Validity & compiles, passes the original class & 1, 2 \\
    Fun, challenge & post-game self-ratings (1--5) & 2 \\
    Perception & skill, resourcefulness, human or AI & 2 \\
    Cost & tokens and price per game & 3 \\
    Rejections, repairs & rejected attempts and their repairs & 3 \\
    \bottomrule
  \end{tabular}
\end{table}

Two levels of analysis run through the results.  Kill rate, evasion
rate, stillborn rate, and validity are properties of individual tests
or mutants, and we report them pooled over all submissions of a player
type, which weights prolific players more heavily and describes
submissions rather than players.  Inferential comparisons instead
aggregate to one value per game or participant before testing, RQ1
pairing games through the same student opponent and RQ2 within the
same student.
\Cref{tab:paired-tests} lists all nine comparisons, each a two-sided Wilcoxon
signed-rank test at \(\alpha=0.05\) with Holm correction within each
RQ; the confidence intervals are
approximate under ties.  Within a class we report the median paired
difference, as the strata are too small to test separately.  For the RQ1 evasion test, evasion against
student-written tests is averaged per game over mutants an observed
test killed.  RQ3 is descriptive throughout.

% Generated by scripts/generate_paper_artifacts.R. Do not edit manually.
\begin{table}
  \centering
  \caption{Inferential comparisons: Wilcoxon signed-rank tests on $n$ matched pairs, with the Hodges-Lehmann shift $\Delta$ and its 95\% CI as LLM minus student, rank-biserial correlation $r$, and Holm-adjusted $p$ within each RQ (pp: percentage points).}
  \label{tab:paired-tests}
  \footnotesize\setlength{\tabcolsep}{4pt}
  \begin{tabular}{@{}lrrrrr@{}}
    \toprule
    Comparison & $n$ & $\Delta$ & 95\% CI & $r$ & $p_{\mathrm{Holm}}$ \\
    \midrule
    \multicolumn{6}{@{}l@{}}{\emph{RQ1: LLM vs.\ student actor, paired by opponent}} \\
    Defender line coverage (pp) & 12 & +33.9 & [+6.7, +58.0] & +0.97 & 0.004 \\
    Defender mutation score (pp) & 12 & +38.3 & [+14.4, +61.5] & +0.92 & 0.005 \\
    Attacker evasion of student tests (pp) & 11 & +17.5 & [-0.8, +34.9] & +0.64 & 0.067 \\
    Tests needed to kill all mutants & 11 & -6.5 & [-9.0, -5.0] & -1.00 & 0.004 \\
    \addlinespace \multicolumn{6}{@{}l@{}}{\emph{RQ2: LLM vs.\ student opponent, paired within student}} \\
    Attacker challenge rating (1--5) & 12 & +1.0 & [+0.5, +2.0] & +1.00 & 0.039 \\
    Attacker fun rating (1--5) & 12 & +0.5 & [0.0, +1.0] & +0.57 & 0.656 \\
    Defender challenge rating (1--5) & 10 & +0.5 & [0.0, +2.0] & +0.52 & 0.656 \\
    Defender fun rating (1--5) & 10 & -0.5 & [-1.5, +0.5] & -0.57 & 0.656 \\
    Defender invalid submissions (pp) & 11 & +12.1 & [-5.1, +33.3] & +0.52 & 0.590 \\
    \bottomrule
  \end{tabular}
\end{table}

\subsection{Threats to Validity}

\noindent\textbf{Internal Validity.}
RQ1 pairs games by student opponent, but outcomes may still depend on
the particular student acting as the human player.  Class and opponent
type are entangled within every pair, since the two games of a pair
are always played on different classes and the classes are unevenly
allocated across conditions.  Of the four RQ1 differences,
\PaperNumClassRobustRqOne{} keep their direction in both class strata,
which are correspondingly small; we qualify the one that does not.
Counterbalancing limits, but cannot eliminate, practice and fatigue
effects.  Participants
could infer opponent identity, affecting play or ratings, and
stochastic LLM output adds run-to-run variation.

\noindent\textbf{External Validity.}
Our small, single-institution sample comprised students familiar with
\cd, playing one-vs-one on two classes.  Results may differ for
novices, teams, other classes, or expert and automated opponents.  We
evaluated a single model, \<gpt-5.2>, with one fixed strategy per
role, so our findings concern that model and those strategies
rather than LLM players in general.  They also concern gameplay,
practice opportunities, and perceived experience over two 30-minute
games, not whether students learned more.

\noindent\textbf{Construct Validity.}
Survival against the observed test pool depends on the available tests
and does not establish mutant equivalence.
%Similarly, the classification of tests that fail on the original class
%comes from re-executing all tests outside the game, so isolated
%environment differences could mislabel individual tests.
%Recomputed kill maps and submission timestamps may misclassify nearly
%simultaneous events.
%; duel resolutions lack timestamps and therefore
%appear alive in time-resolved views.
Human rule-level rejections were not recorded, so the LLM rule
rejections in RQ3 have no student counterpart.

\noindent\textbf{Conclusion Validity.}
The small number of matched games limits statistical power.  Holm
correction limits false positives but reduces power further; small
effects may remain undetected, and descriptive differences should not
be over-interpreted.

%%% Local Variables:
%%% mode: latex
%%% TeX-master: "../main"
%%% End:

\section{Results and Discussion}
\label{sec:results}

LLM players should not simply generate valid code or win games, but
should give students an opponent worth responding to.  The question is
whether this design survives contact with actual students.  A
technically strong player that leaves the student with nothing useful
to do would miss the educational goal just as clearly as an opponent
that cannot sustain the game.

\subsection{RQ1: Effectiveness as Opponents}

An opponent sustains the game only if it creates actions the student
can meaningfully respond to.  This requires a defender that exposes
weak mutants and an attacker whose mutants demand useful tests, but
neither role has to win every game.
Whole-game scores show why effectiveness cannot mean winning:
attackers won \PaperNumAttackerWins{} of the \PaperNumGamesAnalysed{}
games and defenders \PaperNumDefenderWins{}, because \cd rewards mutants
that survive even briefly.  We
therefore assess each LLM role by the practice opportunity it creates
for its student opponent: an attacker should submit mutants that demand
new tests from the student, and a defender should return feedback fast
enough to react to.  The two roles do this in different
ways.

\begin{figure}
  \centering
  \includegraphics[width=\columnwidth]{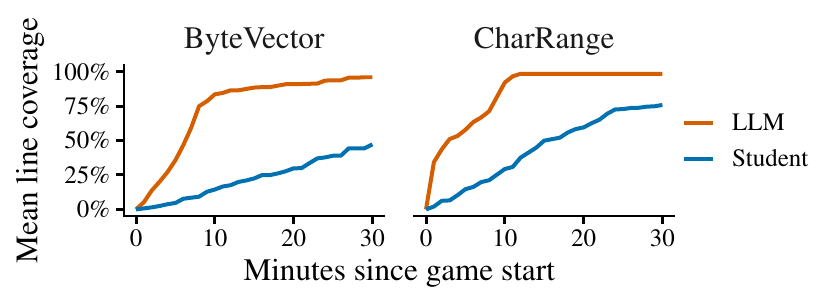}
  \Description{Line chart of mean cumulative line coverage of defender
  test suites over the 30 minutes of a game, by defender type and class
  under test. LLM defenders saturate both classes within about ten
  minutes, student defenders climb slowly throughout.}
  \caption{Mean cumulative line coverage of defender suites over game
  time. LLM defenders saturate the class under test within about ten
  minutes, while student defenders keep climbing until the game ends.}
  \label{fig:coverage-over-time}
\end{figure}

\noindent\textbf{LLM defenders.}
The LLM defender establishes a broad baseline before responding to
individual mutants, which lifts its mean line coverage by the end of
the games: \PaperByteVectorCoverageLlm{} on \<ByteVector> and
\PaperCharRangeCoverageLlm{} on \<CharRange>, compared with
\PaperByteVectorCoverageHuman{} and \PaperCharRangeCoverageHuman{} for
student defenders. Mutation scores show the same advantage
(\cref{tab:defender-quality}).  Across the
\PaperRqOneDefenderCoverageN{} matched pairs both differences were
significant, with large effects and confidence intervals well clear of
zero (coverage: \(\PaperRqOneDefenderCoverageHolmP{}\), \(r =
\PaperRqOneDefenderCoverageEffect{}\); mutation score:
\(\PaperRqOneDefenderMutationHolmP{}\), \(r =
\PaperRqOneDefenderMutationEffect{}\); \cref{tab:paired-tests}), and
both hold within each class.  Within ten minutes, LLM defenders
covered \PaperCovTenMinLlm{} of the class under test and
saturated. Students reached \PaperCovTenMinHuman{} but kept adding
coverage (\cref{fig:coverage-over-time}).

% Generated by scripts/generate_paper_artifacts.R. Do not edit manually.
\begin{table}
  \centering
  \caption{Mean defender suite quality by class under test.}
  \label{tab:defender-quality}
  \begin{tabular}{llrr}
    \toprule
    Class & Defender & Coverage & Mutation score \\
    \midrule
    \<ByteVector> & Student & 48.7\% & 28.8\% \\
    \<ByteVector> & LLM & 96.0\% & 78.5\% \\
    \<CharRange> & Student & 75.8\% & 57.1\% \\
    \<CharRange> & LLM & 98.5\% & 89.6\% \\
    \bottomrule
  \end{tabular}
\end{table}

% Generated by scripts/generate_paper_artifacts.R. Do not edit manually.

Individual tests reveal two notions of quality, breadth and reactivity.  Pooled over all tests
of each type, LLM tests had the higher kill rate over all observed
mutants,
\PaperDefenderTestKillRateLlm{} versus
\PaperDefenderTestKillRateHuman{}.  Student tests instead produced more
fresh kills among currently alive mutants,
\PaperDefenderFreshKillsHuman{} versus \PaperDefenderFreshKillsLlm{}
per submission (\cref{tab:defender-test-quality}), reflecting their
focus on the live mutant in front of them.
The first two tests in \cref{fig:example-tests} show the same
contrast.
%The metrics therefore differ because
%the tests serve different purposes.
Students reactively targeted mutants already in the game, whereas the
LLM defender strategy pre-emptively front-loads a broad suite intended to
expose mutants as soon as they are submitted.  This also explains the
students' lower coverage, since targeting the current mutant gives
little reason to exercise unrelated parts of the class.

% Generated by scripts/generate_paper_artifacts.R. Do not edit manually.
\begin{table}
  \centering
  \caption{Mean individual defender-test effectiveness.}
  \label{tab:defender-test-quality}
  \begin{tabular}{lrrr}
    \toprule
    Defender & Kill rate & Fresh kills & Tests \\
    \midrule
    Student & 36.0\% & 1.11 & 341 \\
    LLM & 49.5\% & 0.48 & 495 \\
    \bottomrule
  \end{tabular}
\end{table}

Technical reliability adds a separate dimension
(\cref{tab:submission-validity}).  Students and LLM defenders encountered
compile errors at similar rates,
\PaperTestCompileFailPctHuman{} and \PaperTestCompileFailPctLlm{}, but
student tests much more often failed on the original class
(\PaperTestFailsOriginalPctHuman{} versus
\PaperTestFailsOriginalPctLlm{}), revealing incorrect expectations
rather than syntax errors.  The last two tests in \cref{fig:example-tests} illustrate this: the
student test misreads \<isNotIn>, while the LLM test pins down the hash
contract, including reversed bounds.
Valid LLM tests were also more explicit, using
\PaperTestAssertsMeanLlm{} of the two permitted assertions on average
and carrying comments in \PaperTestCommentPctLlm{} of cases, against
\PaperTestAssertsMeanHuman{} and \PaperTestCommentPctHuman{} for
student tests of similar length.  Overall, \PaperTestValidPctLlm{} of LLM test submissions were
valid, compared with \PaperTestValidPctHuman{} of student submissions.
For the LLM, RQ3 adds the attempts the rules turned away before this
point; counting those on both sides would narrow its advantage, but
student attempts leave no trace.

% Generated by scripts/generate_paper_artifacts.R. Do not edit manually.
\begin{table}
  \centering
  \caption{Validity of all recorded submissions, pooled over submissions rather than players.  Attempts the \cd rules turned away are filtered out before this point.}
  \label{tab:submission-validity}
  \footnotesize
  \begin{tabular}{@{}llrrrr@{}}
    \toprule
    Kind & Author & Submitted & No compile & Fails orig. & Valid \\
    \midrule
    Defender test & Student & 638 & 146 & 151 & 341 (53.4\%) \\
    Defender test & LLM & 673 & 145 & 33 & 495 (73.6\%) \\
    Mutant & Student & 1,054 & 93 & -- & 961 (91.2\%) \\
    Mutant & LLM & 487 & 2 & -- & 485 (99.6\%) \\
    Duel test & Student & 42 & 21 & 8 & 13 (31.0\%) \\
    Duel test & LLM & 39 & 0 & 0 & 39 (100.0\%) \\
    \bottomrule
  \end{tabular}
\end{table}

% Generated by scripts/generate_paper_artifacts.R. Do not edit manually.
\begin{figure}
\begin{lstlisting}
// LLM defender test (ByteVector):
ByteVector v = new ByteVector(1);
v.putByte(0x7F);
byte[] src = new byte[] { 9, 8, 7, 6, 5 };
v.putByteArray(src, 1, 3);
assertEquals(4, v.length);
assertArrayEquals(new byte[] { 0x7F, 8, 7, 6 },
    java.util.Arrays.copyOf(v.data, v.length));

// Student test (ByteVector):
ByteVector v = new ByteVector(1);
v.put12(6, 7);
v.putByte(67);
assertEquals(67, v.data[3]);

// LLM defender test (CharRange); normalizes to a-e:
CharRange swapped = CharRange.isIn('e', 'a');
assertEquals(83 + 'a' + 7 * 'e' + 0,
    swapped.hashCode());

// Student test (CharRange), fails on the original:
CharRange c = CharRange.isNotIn('a','c');
assertTrue(c.contains('b'));
\end{lstlisting}
  \Description{Four tests. The LLM ByteVector test fills a vector via
  putByteArray with an offset and checks length and content; the student
  ByteVector test writes two values and checks a byte position; the LLM
  CharRange test checks the hash code of a range with reversed bounds;
  the student CharRange test asserts that a negated range contains a
  character inside its bounds, which fails on the original class.}
  \caption{Test quality and validity. The LLM test (top) has the higher
  kill rate (\PaperExampleBroadTestKillRate{} vs.\
  \PaperExampleFocusedTestKillRate{}), the student test below it more
  fresh kills (13 vs.\ 4). The LLM \<CharRange> test encodes the hash
  contract; the student test was rejected because \<isNotIn> yields a
  negated range not containing \codeid{'b'}.}
  \label{fig:example-tests}
\end{figure}

For student attackers, these generally strong tests turn
straightforward mutations into immediate feedback.  Pooling their
mutants, at submission the LLM suite killed
\PaperHumanAttStillbornVsLlm{} of them,
compared with
\PaperHumanAttStillbornVsHuman{} against student defenders, yet
\PaperHumanAttUnkilledVsLlm{} were not killed by any observed test
(\cref{tab:mutant-quality}).  The LLM's pre-emptive
suite already contained checks for many weak mutants, whereas student
defenders more often added a targeted test only after seeing that a
mutant was alive.  The LLM defender thus filters many
weak mutants while leaving students further challenges to discover.

% Generated by scripts/generate_paper_artifacts.R. Do not edit manually.
\begin{table}
  \centering
  \caption{Mean mutant quality indicators by attacker and defender type, pooled over all mutants of a pairing.}
  \label{tab:mutant-quality}
  \small
  \begin{tabular}{llrrrr}
    \toprule
    Attacker & Defender & Unkilled & Evasion & Stillborn & Mutants \\
    \midrule
    Student & Student & 7.0\% & 43.6\% & 4.9\% & 531 \\
    LLM & Student & 5.4\% & 49.2\% & 15.7\% & 485 \\
    Student & LLM & 13.0\% & 50.3\% & 35.6\% & 430 \\
    \bottomrule
  \end{tabular}
\end{table}

\begin{figure}
  \centering
  \includegraphics[width=\columnwidth]{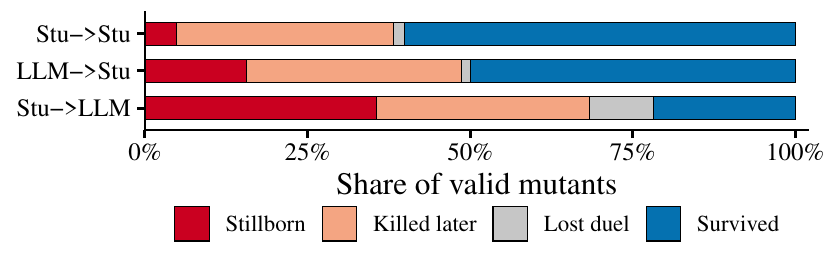}
  \Description{Horizontal stacked bar chart showing, for the three
  attacker-defender pairings, the share of valid mutants
  that were stillborn, killed later by a test, forfeited in an equivalence
  duel, or still alive at the end of the game.}
  \caption{In-game fate of every valid mutant (labels read
  attacker$\rightarrow$defender), reconstructed from kill maps and
  submission timestamps. Lost duel means the author conceded or lost
  an equivalence duel.}
  \label{fig:mutant-fates}
\end{figure}

\begin{figure}
  \centering
  \includegraphics[width=\columnwidth]{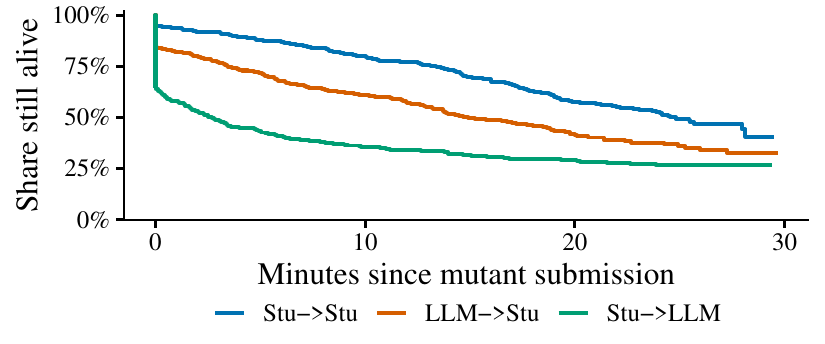}
  \Description{Kaplan-Meier survival curves aligned at each valid
  mutant's submission, showing the share still alive after a given age
  for the three attacker-defender pairings.}
  \caption{Survival curves of valid mutants, aligned at each mutant's
  own submission (labels read attacker$\rightarrow$defender). The initial
  drop represents stillborn mutants; mutants resolved in equivalence
  duels are censored because duels are not timestamped.}
  \label{fig:mutant-survival}
\end{figure}

After submission, the LLM continues testing: non-stillborn mutants
were killed after a median \PaperKillLatencyHumLlm{} seconds, compared
with \PaperKillLatencyHumHum{} seconds against students.  Only
\PaperFateSurvivedHumLlm{} consequently outlived the LLM game, versus
\PaperFateSurvivedHumHum{} against students, and a further
\PaperFateLostDuelHumLlm{} were forfeited in equivalence duels rather
than killed by a test (\cref{fig:mutant-fates});
the lifetime-aligned curves show half gone within
\PaperKmMedianHumLlm{} minutes against the LLM, while mutants decayed
throughout student-versus-student games
(\cref{fig:mutant-survival}).  Yet the LLM defender won only
\PaperNumLlmDefWins{} of \PaperNumLlmDefGames{} games, providing faster
feedback without becoming unbeatable.

% Generated by scripts/generate_paper_artifacts.R. Do not edit manually.

% Generated by scripts/generate_paper_artifacts.R. Do not edit manually.

\noindent\textbf{LLM attackers.}
% Generated by scripts/generate_paper_artifacts.R. Do not edit manually.
\begin{table}
  \centering
  \caption{Equivalence duels, with claims as a share of the pairing's mutants.  Proven: the attacker's test killed the mutant.  Lost: the test failed to kill it, or the game closed first.  Voided: an ordinary test killed it while the claim was pending.  Conceded and lost count as equivalent.}
  \label{tab:equivalence-duels}
  \small\setlength{\tabcolsep}{4pt}
  \begin{tabular}{@{}llrrrrr@{}}
    \toprule
    Attacker & Defender & Claims & Proven & Conceded & Lost & Voided \\
    \midrule
    Student & Student & 20 (3.8\%) & 7 & 3 & 7 & 3 \\
    LLM & Student & 41 (8.5\%) & 34 & 0 & 7 & 0 \\
    Student & LLM & 51 (11.9\%) & 3 & 22 & 21 & 5 \\
    \bottomrule
  \end{tabular}
\end{table}

Pooled over all their mutants, the LLM attacker's unkilled share
against student defenders was close to that of student mutants
(\PaperMutantUnkilledLlm{} vs. \PaperMutantUnkilledHuman{}), and its
evasion was higher (\PaperMutantEvasionLlm{} vs.
\PaperMutantEvasionHuman{}; \cref{tab:mutant-quality}).  Per game the
evasion difference points the same way but is not significant, with a
confidence interval spanning zero (\(\PaperRqOneHumanEvasionHolmP{}\),
\PaperRqOneHumanEvasionCi{} percentage points).  It is also the one
comparison whose direction depends on the class: the median difference
is \PaperEvasionStratumByteVector{} percentage points among the
\PaperEvasionStratumByteVectorN{} pairs whose LLM game fell on
\<ByteVector>, but \PaperEvasionStratumCharRange{} among the
\PaperEvasionStratumCharRangeN{} pairs on \<CharRange>, so the higher
evasion belongs to the harder class rather than to the attacker.  What
does hold on both classes is that its mutants were collectively
narrower: a greedy set-cover estimate required a median of
\PaperRqOneMinimumSetMedianDifference{} fewer tests per game to kill
all killable LLM mutants, and every matched pair pointed that way
(\(\PaperRqOneMinimumSetHolmP{}\), \(r =
\PaperRqOneMinimumSetEffect{}\)).  Its submissions were reliable: only
\PaperMutantCompileFailPctLlm{} failed to compile, compared with
\PaperMutantCompileFailPctHuman{} for students
(\cref{tab:submission-validity}).

Equivalence duels confirm that the low unkilled share is not an
artefact of the observed tests.  Student defenders challenged LLM mutants
more than twice as often as student mutants
(\PaperDuelClaimRateHumanDefVsLlm{} vs.
\PaperDuelClaimRateHumanDefVsHuman{}), but LLM attackers answered
\PaperDuelLlmAttProven{} of \PaperDuelLlmAttClaims{} claims with a
killing test and never conceded one (\cref{tab:equivalence-duels});
the remaining \PaperDuelLlmAttLost{} were lost to a non-killing test
or the end of the game.  Since the LLM attacker could produce a
killing test for its own mutants whenever challenged, the low unkilled
share reflects killable mutants rather than gaps in the observed tests.

The LLM's weakness was repetition: \PaperMutantStillbornLlm{} were
killed immediately, vs. \PaperMutantStillbornHuman{} of student
mutants, because its narrow focus repeatedly encountered existing
tests.  Its mutants therefore demand real tests of a student defender,
but fewer of them and in fewer places.

\rqanswer{Both roles sustain the game, but offer different practice:
  LLM defenders answer with broad suites and rapid feedback without
  becoming unbeatable, whereas LLM attackers match student attackers
  on how often their mutants are killed while demanding a narrower set
  of tests.}
%; their descriptively
%  higher evasion holds only on one of the two classes.}

\subsection{RQ2: Effects on Students}

An effective opponent can still be a poor teaching intervention if it
causes students to disengage or narrows the activity they practise.
The student-facing results mirror the asymmetry of RQ1: replacing a
student attacker had little observable effect on defenders, whereas
the stronger LLM defender changed both the challenge and the resulting
attacker play.

\begin{figure}
  \centering
  \includegraphics[width=\columnwidth]{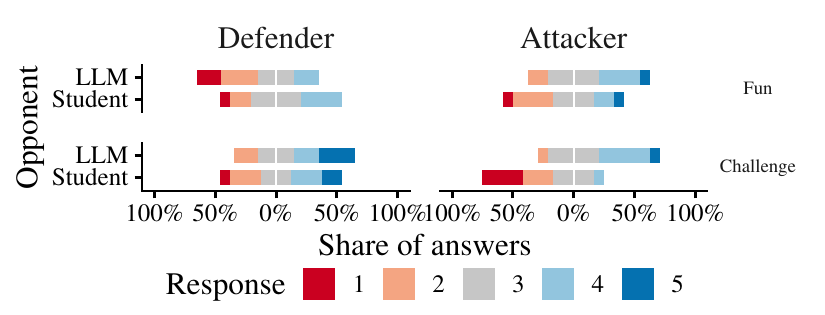}
  \Description{Diverging stacked bar charts of student fun and challenge
  ratings on five-point scales, by role and opponent type.}
  \caption{Student-reported fun and challenge after each game on
  five-point scales (1: not fun/challenging; 3: neutral; 5: very
  fun/challenging).}
  \label{fig:human-experience}
\end{figure}

\begin{figure}
  \centering
  \includegraphics[width=\columnwidth]{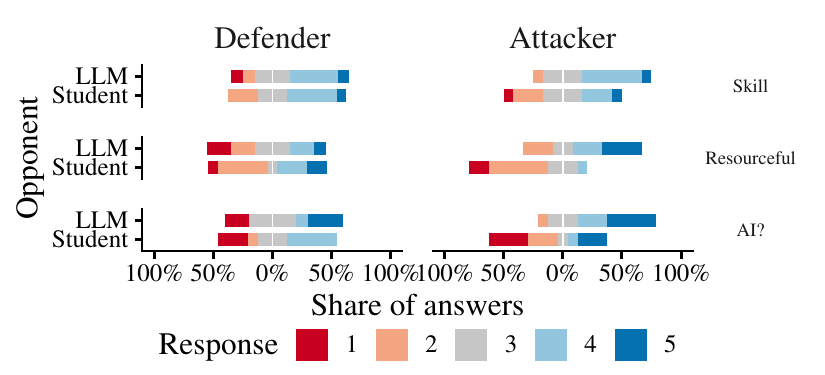}
  \Description{Diverging stacked bar charts of how human players rated
  their opponent's programming skill, resourcefulness, and whether the
  opponent was human or AI, split by player role and opponent type.}
  \caption{Student ratings of the opponent on five-point scales: 1--5
  runs from beginner to expert, not to very resourceful, and certainly
  human to certainly AI; 3 is neutral.}
  \label{fig:opponent-perception}
\end{figure}

\noindent\textbf{Student defenders.}
For students in the defender role, the LLM attacker was a largely
transparent substitute across experience, behaviour, and perception.
Across the \PaperPairedDefFunN{} matched defenders they reported no
significant difference in fun (\(\PaperPairedDefFunHolmP{}\)) or
challenge (\(\PaperPairedDefChallengeHolmP{}\)) in
\cref{fig:human-experience}, though the confidence intervals in
\cref{tab:paired-tests} leave room for moderate differences either
way, and neither rating is stable across classes: the median difference
in challenge is \PaperDefChallengeStratumByteVector{} among the
\PaperDefenderLlmGamesByteVector{} defenders whose LLM game fell on
\<ByteVector> and \PaperDefChallengeStratumCharRange{} among the
\PaperDefenderLlmGamesCharRange{} on \<CharRange>, and fun points the
other way on the two classes (\PaperDefFunStratumByteVector{} against
\PaperDefFunStratumCharRange{}).  Their play was similarly stable: they
submitted \PaperHumanDefTestsVsLlm{} tests per game against the LLM
and \PaperHumanDefTestsVsHuman{} against students, with similar
mutation scores of \PaperHumanDefMutationVsLlm{} and
\PaperHumanDefMutationVsHuman{}.  Pooled over
submissions, the invalid-submission rate against the LLM was higher,
\PaperDefInvalidVsLlmPct{} rather than \PaperDefInvalidVsHumanPct{},
but the comparison of per-student shares was not significant
(\(\PaperPairedDefInvalidHolmP{}\), $n=\PaperPairedDefInvalidN{}$), so
this is a property of the submission pool rather than a shift in how
individual students played.  Defenders rated LLM and student attackers similarly in
\cref{fig:opponent-perception}.  The LLM attacker's median submission
interval of \PaperGapLlmAtt{} seconds was no faster than the students'
\PaperGapHumanAttVsHuman{} and \PaperGapHumanAttVsLlm{} seconds; those
who did identify it pointed to its concentration on a few methods.  The LLM attacker therefore preserved the defender activity
without noticeably changing how it felt.

\noindent\textbf{Student attackers.}
For students in the attacker role, experience, behaviour, and
perception all changed.  The median challenge rating rose significantly from
\PaperAttChallengeMedVsHuman{} against student defenders to
\PaperAttChallengeMedVsLlm{} against the LLM
(\(\PaperPairedAttChallengeHolmP{}\), \(n =
\PaperPairedAttChallengeN{}\), \(r =
\PaperPairedAttChallengeEffect{}\)); on neither class did a
participant rate the LLM game as less challenging.  Fun was
descriptively higher, at \PaperHumanAttFunVsLlm{} rather than
\PaperHumanAttFunVsHuman{}, but not significantly so
(\(\PaperPairedAttFunHolmP{}\)), and it comes from the \<CharRange>
pairs alone: the median difference there is
\PaperAttFunStratumCharRange{}, against
\PaperAttFunStratumByteVector{} on \<ByteVector>.  Their play
changed with this experience: students produced fewer valid mutants
per game, \PaperHumanAttMutantsVsLlm{} rather than
\PaperHumanAttMutantsVsHuman{}, yet scored slightly more,
\PaperHumanAttPointsVsLlm{} rather than
\PaperHumanAttPointsVsHuman{} points.  Since a mutant earns a point
for every test it survives, the denser LLM suite lifts that score
without making the mutants better.  Both mutant-level shifts reported above, more killed on arrival and
more never killed at all, are consistent with more selective play.

A strong defender gives students a reason to move beyond obvious
operator changes.  \Cref{fig:example-mutants-subtle} shows two student
mutants that no test killed: their effects emerge only outside the
short range or once a vector exceeds 32767 bytes.  Test-resistance
does not necessarily imply subtlety, however; the LLM example in the
same figure is an equivalent control-flow rewrite.  Even so, the
stronger opponent did not stall the activity: student attackers
maintained about \PaperLiveMutantsPlateauHumLlm{} live mutants from
the tenth minute onwards, continuing to submit as the LLM defender
killed, while live mutants accumulated throughout games against
student defenders.

The LLM defender was also conspicuous.  The median
LLM defender submitted its first test after \PaperMedianFirstTestLlm{}
seconds and produced \PaperTestsFirstFiveLlm{} tests in the first five
minutes, whereas student defenders needed \PaperMedianFirstTestHuman{}
seconds and produced \PaperTestsFirstFiveHuman{}.  Attackers
consequently rated LLM defenders as more resourceful and leaned
clearly towards ``AI'' in \cref{fig:opponent-perception}.  The LLM
defender therefore created a tighter and more demanding feedback loop
without reducing enjoyment, but was not a transparent substitute for a
peer.

% ----------------------------------------------------------------------
% EXAMPLE PROVENANCE: subtle student mutants that survived
% the broad LLM suites versus an equivalent LLM rewrite.
% Student mutant 882 (game 332, player 1192, user 103,
% mutants/mp/332/103/00000019/, never killed) exploits the int parameter
% of putShort: the modulo only changes the written byte once the
% argument exceeds the short range (s >= 999*256), which no test
% exercised. Student mutant 371 (game 327, player 1148, user 111,
% mutants/mp/327/111/00000009/, never killed) narrows the length
% variable to short, observable only once the vector exceeds 32767
% bytes. LLM mutant 597 (game 324, player 1154, user 5 AI_Attacker,
% mutants/mp/324/5/00000027/, never killed) replaces a break by the
% assignments the code after the loop would perform anyway, an
% equivalent control-flow rewrite.
\begin{figure}
\begin{lstlisting}
// Student mutant in putShort (never killed):
- data[length++] = (byte) (s >>> 8);
+ data[length++] = (byte) ((s >>> 8) % 999);
// Student mutant in putShort (never killed):
- int length = this.length;
+ short length = (short) this.length;
// LLM mutant in putUTF8 (never killed):
- break;
+ length = len;
+ return this;
\end{lstlisting}
  \Description{Three mutant diffs: a modulo added to a shifted value,
  an int variable narrowed to short, and a break replaced by an
  assignment and a return.}
  \caption{Mutants that no test in the study killed. The student
  mutants (top, middle) act only outside the short range or above
  32767 bytes; the LLM mutant (bottom) merely replicates the replaced
  \codeid{break}.}
  \label{fig:example-mutants-subtle}
\end{figure}
% ----------------------------------------------------------------------

% Generated by scripts/generate_paper_artifacts.R. Do not edit manually.

% Generated by scripts/generate_paper_artifacts.R. Do not edit manually.

\noindent\textbf{Equivalence duels.}
The main pedagogical risk appeared in equivalence duels.  The LLM
defender's threshold heuristic claimed \PaperDuelClaimRateLlmDef{} of
student mutants, compared with \PaperDuelClaimRateHumanDefVsHuman{} in
student-versus-student games (\cref{tab:equivalence-duels}).  Students
defeated only \PaperDuelHumanAttVsLlmProven{} of the
\PaperDuelHumanAttVsLlmClaims{} claims with a killing test, conceded
\PaperDuelHumanAttVsLlmConceded{}, and lost
\PaperDuelHumanAttVsLlmLost{} to a non-killing test or the end of
the game; the LLM's ordinary tests killed the other
\PaperDuelHumanAttVsLlmVoided{} before the duel was resolved.
Technical difficulty
contributed, since only \PaperDuelTestValidHumanVsLlm{} of the
\PaperDuelTestAttemptsHumanVsLlm{} duel tests they submitted in these
games were valid,
but at least \PaperDuelLlmDefClaimsKillable{} claimed mutants were
actually killable according to our kill-map analysis.  The claims cost
students \PaperDuelPointsForfeitedVsLlm{} points, against
\PaperDuelPointsForfeitedHumanHuman{} forfeited in
student-versus-student games.
\Cref{fig:example-duel} contrasts the two sides on the same
\codeid{enlarge(1)} to \codeid{enlarge(2)} mutation.  Claiming a killable mutant is not itself a flaw: demonstrating
non-equivalence is precisely the skill the duel mechanic practises.
But when claims arrive faster than students can answer them, the
exercise ends in concession or a lost duel rather than practice; as a
difficulty setting it therefore needs a controlled pace.

% ----------------------------------------------------------------------
% EXAMPLE PROVENANCE: the two sides of an equivalence duel.
% The same enlarge mutation occurred on both sides of the study. When a
% student defender claimed the LLM's version (mutant 462, game 324,
% player 1154, user 5 AI_Attacker, mutants/mp/324/5/00000012/), the LLM
% answered with duel test 700 (game 324, player 1154,
% tests/mp/324/5/original/00000006/), a three-line proof including the
% explanatory comment. When the LLM defender claimed the student's
% version (mutant 325, game 327, player 1148, user 111,
% mutants/mp/327/111/00000003/, DECLARED_YES), the student conceded; the
% duel attempts of that student in the same game include test 526
% (tests/mp/327/111/original/00000001/), aimed at an enlarge mutant but
% rejected with three compile errors in as many lines: a typo in the
% class name, missing semicolons, and a call to the private enlarge
% method. Note: the game logs do not record which claim an attempt
% answered, so test 526 can only be attributed to the enlarge area, not
% to mutant 325 specifically.
\begin{figure}
\begin{lstlisting}
// Claimed mutant (identical on both sides):
- enlarge(1);
+ enlarge(2);
// The LLM's killing test:
ByteVector v = new ByteVector(1);
v.putByte(0x11);
v.putByte(0x22); // triggers enlarge
assertEquals(2, v.data.length);
// A student's rejected attempt (does not compile):
ByteVetor bv = new ByteVector()
bv.enlarge(32)
assertEquals(160, bv.length)
\end{lstlisting}
  \Description{A mutant diff changing enlarge(1) to enlarge(2), the
  LLM's killing test checking the capacity of the internal array, and
  a student's duel attempt with a typo in the class name, missing
  semicolons, and a call to a private method.}
\caption{The same \<enlarge> mutation in two duels. When challenged,
  the LLM attacker killed its version with the three-line test shown;
  the student who wrote the other version conceded, and their duel
  attempts in that game failed validation, like the shown test with
  three compile errors.}
  \label{fig:example-duel}
\end{figure}
% ----------------------------------------------------------------------

Students were divided about meeting LLM opponents again: of
\PaperFutureInterestN{} answers, \PaperFutureInterestPositive{} were
positive and \PaperFutureInterestNegative{} negative, with a neutral
median of \PaperFutureInterestMedian{} in both roles.

\rqanswer{Student defenders played and felt much the same against
  LLM attackers.  Student attackers reported more challenge against
  LLM defenders and submitted fewer mutants, more of which no test in
  the study killed.  Students recognised LLM defenders but not
  attackers.}
%These are differences in gameplay and
%  perceived experience, not in measured learning.}
%from student
%  attackers during play.}

\subsection{RQ3: Classroom Deployment}

RQ1 and RQ2 establish that the LLM players can sustain games with
students, but effectiveness alone does not make an opponent suitable
for teaching.  Classroom deployment also requires control over the
practice the player creates and predictable operating effort at course
scale, both of which the student games and LLM conversation logs expose
in practical terms.

\noindent\textbf{Behavioural control.}
Pace comes first, because late submissions leave defenders little time
to respond.  \PaperLateUnkilledPct{} of mutants submitted in the final
five minutes outlived the game, compared with \PaperEarlyUnkilledPct{}
of earlier mutants.  The LLM attacker placed \PaperLateMutantShareLlm{}
of its mutants in this safe window, compared with
\PaperLateMutantShareHuman{} for students.  A single fixed interval is
therefore insufficient: instructors should control both the overall
cadence and an end-game slowdown or cutoff for attackers.

The LLM attacker mutated only \PaperAttackerMethodsLlm{} distinct methods per
game on average and concentrated \PaperTopMethodShareLlm{} of its
mutants in one method.  Students covered
\PaperAttackerMethodsHuman{} methods, with a top-method share of
\PaperTopMethodShareHuman{}.  Syntactic variety does not compensate for this narrow scope:
\PaperMutantMultiLinePctLlm{} of LLM mutants changed multiple lines,
against \PaperMutantMultiLinePctHuman{} of student mutants, yet stayed
within the same few methods.  \Cref{fig:example-mutants-camouflage} shows why: one LLM
mutant hid an XOR among arithmetic identities spread across 14 changed
lines in \<putUTF8>, whereas the student examples are direct
single-token operator changes.  A configurable
target-selection policy should balance focus and exploration.

% Provenance: LLM mutant 615 (game 324) spreads 14 changed lines over
% putUTF8, with the XOR as the behavioural change. Student mutants 1384
% (game 339) and 671 (game 322) are classic single-token changes.
\begin{figure}
\begin{lstlisting}
// LLM mutant in putUTF8: 14 changed lines, one real change
- data[len++] = (byte) c;
+ data[len++] = (byte) (c ^ 1);
- data[len++] = (byte) charLength;
+ data[len++] = (byte) (charLength
+     + (charLength >>> 31)); // identity for charLength >= 0
// Student mutants: classic single-token flips
- if (c >= '\001' && c <= '\177') {
+ if (false) {
- enlarge(len);
+ enlarge(0);
\end{lstlisting}
  \Description{Mutant diffs: an XOR added to a written character
  surrounded by arithmetic no-ops, a condition replaced by false, and
  an enlarge argument replaced by zero.}
  \caption{Camouflage versus classic mutation. The LLM mutant hides
  one behavioural change (the XOR) among arithmetic identities spread
  over 14 lines; student mutants are typically single-token flips.}
  \label{fig:example-mutants-camouflage}
\end{figure}

The ten-test rule issued so many claims that
students conceded or lost duels on mutants the observed tests could
kill.  A
teaching-oriented strategy should assess a mutant before claiming it,
or reserve claims for mutants repeated tests have failed to kill.
If killable mutants are claimed deliberately as exercises, instructors
should control their rate and difficulty.

Pace and claim policy are set by the strategy, not the model: the
interval is a parameter and the claim rule never calls the LLM, while
target diversity follows from the two-stage attacker prompt.  Model
choice, prompt templates, and the interval are already configurable
(\cref{fig:llm-config}); the end-game cutoff, claim policy, and
target selection should be as well.

\noindent\textbf{Technical reliability and repair.}
The conversation logs close the gap left by
\cref{tab:submission-validity} by recording the attempts the rules
turned away, and the two roles fail in different places.  Defender
attempts in both phases triggered \PaperLlmDefCompileRejections{} compile-error
repairs, \PaperLlmDefFailsOriginalRejections{} repairs after failing
on the original class, and \PaperLlmDefRuleRejections{} rule-level
repairs, so its dominant failure is ordinary compilation.  The first
two counts coincide with the table, since the game records a test
before requesting a repair.  The attacker is the opposite case, with
\PaperLlmAttRuleRejections{} rule-level repairs, mostly for duplicate
mutants, against only \PaperLlmAttCompileRejections{} compile errors.
Its near-perfect compile rate therefore overstates how smoothly it
played: most of its discarded work was filtered one step earlier by
the duplicate rule, the same repetitiveness that appeared as a high
stillborn rate above.  Bounded retries keep both players playing, but
the attacker loses its effort at the rule stage rather than at the
compiler.

\noindent\textbf{Operational cost.}
\Cref{tab:operational-costs} places these failures alongside token
usage.  An average defender game used
\PaperMeanLlmDefenderInputTokens{} input and
\PaperMeanLlmDefenderOutputTokens{} output tokens; an attacker game
used \PaperMeanLlmAttackerInputTokens{} and
\PaperMeanLlmAttackerOutputTokens{}, respectively.  At the \<gpt-5.2>
prices of July 2026, this corresponds to approximately
\PaperDefenderGameCostUsd{} per defender game and
\PaperAttackerGameCostUsd{} per attacker game, and the LLM usage of
the entire study cost less than \$10.  Providing one LLM game to each
of a hundred students would therefore cost under \$100.  This is
compatible with controlled classroom use, and smaller or self-hosted
models can reduce it further.  Repairs drive the input cost, since
every attempt resends the class.  They usually pay off, though: of the
\PaperRepairConvsAtt{} attacker conversations that needed a repair,
\PaperRepairSuccessAtt{} still ended in a valid submission, as did
\PaperRepairSuccessDef{} of \PaperRepairConvsDef{} for the defender
and \PaperRepairSuccessSuite{} of \PaperRepairConvsSuite{}
initial-suite tests.  Only \PaperRepairExhausted{} exhausted the
limit; \PaperRepairCutOff{} were cut off by the end of the game and
\PaperRepairNoReply{} received no reply.

% Generated by scripts/generate_paper_artifacts.R. Do not edit manually.
\begin{table}
  \centering
  \caption{Operational indicators from the LLM conversations.}
  \label{tab:operational-costs}
  \footnotesize
  \begin{tabular}{llr}
    \toprule
    Role & Indicator & Value \\
    \midrule
    Defender & Mean input tokens per game & 105k \\
    Defender & Mean output tokens per game & 8k \\
    Defender & Compile-error repairs & 145 \\
    Defender & Fails-on-original repairs & 33 \\
    Defender & Rule-level repairs & 57 \\
    Attacker & Mean input tokens per game & 80k \\
    Attacker & Mean output tokens per game & 28k \\
    Attacker & Compile-error repairs & 2 \\
    Attacker & Rule-level repairs & 303 \\
    Attacker & \quad of which duplicate mutants & 268 \\
    \bottomrule
  \end{tabular}
\end{table}

\rqanswer{For the evaluated model and strategies, classroom
  deployment is feasible at the observed per-game cost, provided
  instructors control pace, mutation diversity, repair limits, and
  equivalence claims.}

%%% Local Variables:
%%% mode: latex
%%% TeX-master: "../main"
%%% End:

\section{Related Work}
\label{sec:related-work}

%These results build on three strands of research: \cd as a testing
%game, LLM support in software testing education, and LLM-based test
%and mutant generation.

The original \cd prototype~\cite{codedefenders_game} established the
two roles and equivalence duels, but required two humans.  Multiplayer
games yielded stronger tests and mutants than automated
tools~\cite{codedefenders_crowdsourcing}; its single-player
mode~\cite{clegg2017teaching} instead offers snapshots rather than our
fully interactive games.
A semester-long integration with 123 students and 197 team games found
high engagement and improving tests, but difficulty balancing games as
activity varied~\cite{codedefenders_gamification}; later reports refined
assessment~\cite{codefenders_graded}.  Unlike this longitudinal work, we
compare opponent types within students in fixed games.

An evaluation of a GPT-3.5-based assistant in
\cd~\cite{mezzaro_ai_defenders} answered open-ended student questions
during games.  In a within-student study with 37 students, many
participants requested complete tests, trusted incorrect code, and on
average produced fewer useful artifacts with access to the assistant.
Our intervention shares the platform-level integration and the focus
on student behaviour, but casts the LLM as an opponent rather than a
supportive chatbot.

LLMs can produce useful unit tests, but also uncompilable code,
hallucinated APIs, and weaker tests than specialised
generators~\cite{llm_unit_tests,llms_tests_hallucinate}.  Prior work
on generating mutants~\cite{tip2025llmorpheus,wang2026boosting,llm_mutants}
and targeted
tests~\cite{harman2025mutation,wang2026mutation,straubinger2025mutation},
and on detecting equivalent mutants~\cite{tian2024large}, isolates
the generated artifacts; we expose the same failures within student
interaction, where timing and repetition also affect the learning
activity.

CDBench~\cite{CDBench} also assigns LLMs the two \cd roles, but pits
models against each other to create a zero-sum benchmark of mutant and
targeted-test generation.  Its objective is to distinguish model
capabilities without a static dataset.
%, and its results highlight
%validity and equivalence as threats to benchmark scores.
Our system instead runs ordinary games with students and evaluates one
fixed strategy per role, focusing on
%.  This changes both the unit of analysis
%and the success criterion: model ranking gives way to
student experience, behavioural adaptation, the breadth of practice,
and operational feasibility in a course.

%%% Local Variables:
%%% mode: latex
%%% TeX-master: "../main"
%%% End:

\section{Conclusions}
\label{sec:conclusions}

We introduced LLM players to help students practise mutation testing
in \cd.  In a study with \PaperNumParticipants{} undergraduates,
%LLM
%players sustained meaningful games.
LLM defenders produced stronger suites on coverage and mutation score,
although the game's scoring, which rewards a mutant for every test it
survives, rarely turned this into won games.  LLM attackers matched
students on how often their mutants were killed and required narrower
killing-test sets.
%; their higher evasion held on one
%class only and was not significant.
Attackers reported greater challenge against LLM defenders, while fun
did not differ significantly.  Against LLM defenders, students
submitted fewer mutants, but a larger share of them was killed by no
test written in any game of the study, suggesting more selective
play.  However, students lost most equivalence duels against the LLM
defender's frequent claims, often surrendering mutants that were in
fact killable.
%, and most of their own killing-test attempts in these duels
%failed validation.

These results make LLM players a practical addition to \cd: at
under \$10 for the whole study, they let students practise on demand
and let instructors fill and balance classroom games.  The players
were not indistinguishable from peers, as students recognised LLM
defenders by their pace and volume, LLM attackers concentrated on few
methods, and voluntary interest was divided.  These differences are
not obstacles but the design space of a teaching opponent: pace,
target diversity, repair limits, and claim policy are set by the
strategy, not the model, so a teaching-oriented strategy can tune how
demanding and varied the practice is, with LLM players presented
openly as pedagogical opponents.  Our findings describe gameplay and
perceived experience for one model and one strategy per role.  Future
work should compare models, including self-hosted ones, design
strategies that adapt to the student, and measure whether the
practice turns into learning.

The LLM players are integrated into the source code of \cd,
available at:
\begin{center}
  \url{https://github.com/CodeDefenders/CodeDefenders}.
\end{center}

\begin{acks}
  This work is supported by \grantsponsor{FR 2955/3-3}{Deutsche
    Forschungsgemeinschaft~(DFG) project FR 2955/3-3 ‘PetBlock:
    Didaktik und Technik für Feedback in Block-Basierter
    Programmierung’}{https://gepris.dfg.de/gepris/projekt/418126274}.
\end{acks}

%%% Local Variables:
%%% mode: latex
%%% TeX-master: "../main"
%%% End:

\balance

\bibliographystyle{ACM-Reference-Format}
\bibliography{papers}

\end{document}